# Conical Refraction: phenomenon and applications

**Diana Galiakhmetova[1*], Nawal Mohamed[1], Fatima Khanom[1], Shakti Singh[1], Anton Sdobnov[2], Ivan Lopushenko[2], Alexander Bykov[2], Igor Meglinski[1] and Edik Rafailov[1]**

[1] Aston Institute of Photonic Technologies, Aston University, Birmingham, UK
[2] Optoelectronics and Measurement Techniques, University of Oulu, Oulu, Finland
*Correspondence: E-mail: d.galiakmetova.aston.ac.uk

## Status

Conical Refraction (CR) is an optical phenomenon that occurs when a light beam propagates along the optic axis of a biaxial crystal, experiences a 3D beam reshaping, and refracts into a hollow light cylinder [1]. This phenomenon is recognised as an efficient method for generating complex structured light with finely tunable orbital and spin angular momentum (OAM, SAM, respectively) [2], including non-integer or fractional topological charges, and with a continuously varying vector polarisation landscape. CR uniqly provides a powerful natural mechanism to give these properties without conventional modulators or diffractive elements. CR also offers compact few $mm^3$ system size, exceptionally broad operation from ultraviolet to mid-infrared wavelength range, and a high damage threshold ($>10\ J/cm^2$), far exceeding that of spatial light modulators ($<0.1\ J/cm^2$).

In parallel, recent demonstrations that OAM-carrying light preserves its phase structure through strongly scattering media [3] have reshaped expectations for structured-light propagation in complex environments and opened a new frontier in which CR found applications in high-dimensional information encoding and telecommunication [4], polarisation metrology [5], optical trapping and tweezing [6,7], compact integrated photonic systems (isolators [8], resonators [9] and lasers [10]), and quantum-informed diagnostics (fluorescence imaging [11] and cancer detection [12, 13]) (Figure 1).

For CR, the next 5–15 years will be shaped by progress in biaxial crystal growth, CR metamaterials and fibre enginering, OAM control through piezo and electro-optic modulation, metasurface-enabled sensing, CR integration with Mueller Matrix Polarimetry, and quantum biophotonics such as non-invasive glucose monitoring and probes of hidden phase correlations in scattered structured light. These advances and precise control of phase and polarisation will lead to the development of super-resolution microscopes, on-chip CR beam generators, quantum-polarisation hybrid encoding, and 3D trapping systems.

## Current and future challenges

CR attracts scientific interest because of its unique OAM properties and strong sensitivity to changes in the refractive index (up to $10^{-6}$) in the medium it propagates through [13]. However, the development of advanced CR-based bio-censoring tools and point-of-care settings will depend on the maturation of crystal engineering techniques capable of producing biaxial materials with reproducible and precisely controlled optical anisotropy. While tungstate crystals such as $KGd(WO_4)_2$ have driven most recent progress [10,13,14], their properties are still limited by residual stress fields and doping inhomogeneities inherent to conventional growth methods. Uniformity of the refractive indices, quality of polished edges, internal stress, and crystal purity directly affect the CR generation. Improving crystal-growth techniques, expanding the options of biaxial crystal materials such as metamaterials or optical fibres, and exploring methods for the crystal footprint miniaturisation are essential for integrated photonics, LEDs, and on-chip applications.

Alongside material advances, the optical engineering framework must evolve from laboratory prototypes into stable, manufacturable instruments. CR systems demand exceptionally precise alignment because even microradian-scale drifts can distort the ring pattern symmetry and alter the OAM distribution.

The unique diagnostic potential of CR becomes especially apparent when considering its natural production of fractional OAM states [2,6,13] and azimuthally varying polarisation structures [5]. These beams respond sensitively to subtle refractive-index gradients and to local anisotropy, making them ideally suited for probing structurally heterogeneous specimens. Changes associated with early tumour development, neurodegeneration or stromal remodelling inevitably alter tissue birefringence, chirality and scattering anisotropy. Such alterations are encoded directly into the intensity, phase and polarisation structure of fractional-OAM CR beams. Unlike classical polarimetric methods, which often require sequential acquisition, CR illumination intrinsically multiplexes information: different azimuthal regions of the ring interrogate different anisotropy axes, while neighbouring fractional OAM states respond differentially to nanoscale refractive-index variations. The additional study of this topic is required because fractional charge sweeping can offer a spectroscopic topological contrast, analogous to wavelength scanning, where each fractional charge probes a slightly different depth range or structural sensitivity.

In addition, the dual-cone geometry of CR may imprint distinctive localisation behaviours within scattering media [15], including spiral or anisotropic speckle correlations that reflect both the OAM topology and the underlying tissue microstructure. Understanding how CR beam topology couples to the optical properties of biological constituents, such as collagen fibres, myelin sheaths, keratin assemblies or glucose-bearing fluids, will be essential for exploiting these effects for quantitative diagnosis.

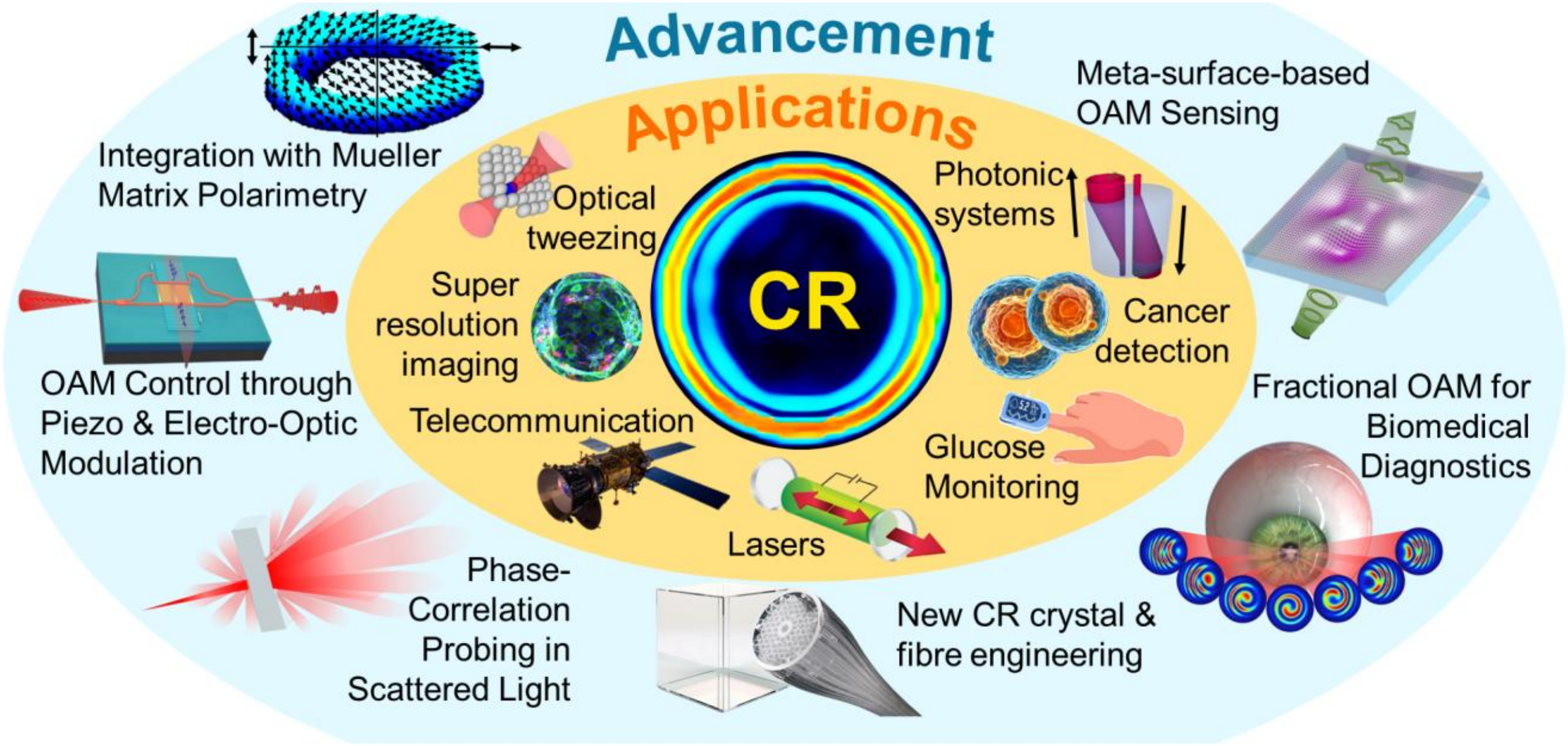

**Figure 1.** Applications and potential advances of conical refraction (CR).

## Advances in science and technology to meet challenges

Microgravity crystal growth offers a promising route toward stress-free biaxial structures whose optical axes remain uniform. Also, improved control of gradient doping, ideally to within a few tenths of a percent, would allow systematic tuning of the conicity parameter with the phase fidelity required for quantitative sensing and high-dimensional OAM generation. Exploration of diamond-based or perovskite-based synthetic CR media may further extend operational bandwidths and power-handling capabilities for next-generation photonic and quantum devices. Moreover, a transformative future direction lies in the development of dynamically tunable CR, in which the conicity angle and OAM output can be modulated without mechanical adjustment. Ferroelectric crystals combine natural biaxiality with strong electro-optic coefficients, suggesting that applied electric fields might actively tune the interaxial separation. At the same time, novel discoveries in metamaterials and engineered anisotropic media [16] may open a new class of synthetic alternatives that generate the CR phenomenon. These materials could offer tuneable angles between optical axes, wavelength-selective behaviour, engineered dispersion and tunable fractional charge output, all within footprints compatible with on-chip integration. In long term, engineered biaxiality produced by meta-surfaces or structured optical fibres could supersede natural crystals entirely.

Recent progress in acousto-optic-driven active alignment platforms [17], combined with closed-loop feedback schemes that monitor ring symmetry in real time, points the way toward long-term stability in realistic environments. Thermally compensated crystal mounts, designed to maintain angular stability even under fluctuating laboratory conditions, will be crucial for reliable CR operation in field-deployable sensors or biomedical diagnostic systems. Extending CR platforms into the infrared wavelength region, where scattering losses are reduced, could support deeper penetration in biological tissues, more uniform ring intensity, and compatibility with telecom-band quantum interfaces.

The polarisation landscape of CR beams creates further avenues for innovation. CR produces spatially varying superpositions of left- and right-circularly polarised components, whose relative phase shifts continuously across the ring. The combination of CR illumination with Mueller matrix polarimetry is likely to lead to new measurement paradigms. In addition, CR is uniquely suited for probing the “hidden coherence” recently revealed in nominally depolarised multiply scattered light [18]. CR-based polarimetric analysis may allow early detection of protein conformational changes or subtle microstructural reorganisations that precede morphological symptoms of disease. Extending this concept toward fractional-OAM vector beams raises the possibility of retrieving depth-dependent or composition-specific information and may even enable “quantum-inspired” diagnostic modalities, in which classical structured light mimics the sensitivity advantages normally associated with quantum-correlated states (see Figure 1).

These advances are highly desirable for high-dimensional quantum key distribution, adaptive optical manipulation, emerging photonic computing schemes and rapid optimisation of diagnostic contrast in heterogeneous tissues.

## Concluding remarks

CR is increasingly recognised as a uniquely powerful mechanism for generating structured light fields for biomedical diagnostics, high-dimensional communication, quantum sensing, and wearable photonics. Improved CR materials such as bulk biaxial crystals with electro-optic or liquid-crystal modulators, meta-surfaces or optical fibre will provide system stability, while integrated architectures will bring CR from laboratory benches into clinical point-of-care screening, non-invasive monitoring or implanted optical platforms. In this emerging landscape, fractional vector OAM states generated through CR may offer some of the most sensitive optical probes available, capable of detecting nanoscale structural changes, navigating through turbid biological environments with phase information encoding, pushing the field to the next level, opening new possibilities for next-generation quantum imaging, sensing, and optical analysis.

## Acknowledgements

The work has been supported by the European Union’s Horizon 2020 research and innovation programme under grant agreement No.863214 - OPTIPATH project Pathfinder, European Innovation Council, European Cooperation in Science and Technology (COST) Action CA21159 - “Understanding light–biological surface interactions: possibility for new electronic materials and devices (PhoBioS)", and COST Action CA23125 - “The mETamaterial formalism approach to recognize cAncer (TETRA)".